\pdfoutput=1
\documentclass[9pt,conference]{IEEEtran}
\IEEEoverridecommandlockouts
\usepackage{amsmath,amssymb,amsthm}
\usepackage{graphicx}
\usepackage{booktabs}
\usepackage{enumitem}
\usepackage{wrapfig}
\usepackage{flushend}
\usepackage{blkarray}
\usepackage{multirow}
\usepackage[table]{xcolor}
\usepackage{tikz}
\usetikzlibrary{shapes.geometric,arrows.meta,positioning,calc,decorations.pathreplacing,patterns}
\usepackage{cite}
\usepackage[hidelinks,pdfauthor={Hanyu Wang and Jason Cong},pdftitle={Exploiting Pauli Commutation Don't-Cares for Global Clifford+T Optimization}]{hyperref}
\usepackage[capitalise,noabbrev]{cleveref}
\definecolor{tlblue}{HTML}{4A6FA5}
\definecolor{tlgreen}{HTML}{5BA585}
\definecolor{tlred}{HTML}{A31F34}
\definecolor{tlplum}{HTML}{7A5C90}
\definecolor{tlgray}{HTML}{B4BAC2}
\definecolor{lsirorange}{HTML}{A3702C}
\definecolor{rowtint}{HTML}{F3F5F8}
\definecolor{ident}{HTML}{F0F2F4}
\definecolor{pauliz}{HTML}{78B4C6}
\definecolor{paulix}{HTML}{DE9C82}
\definecolor{pauliy}{HTML}{9A7BBE}
\definecolor{structuregray}{HTML}{697686}

\newcommand{\Fb}{\mathbb{F}_2}
\newcommand{\Ze}{\mathbb{Z}_8}

\newcommand{\Pt}[1]{\texttt{#1}}

\newcommand{\Id}[1]{\mathbb{I}^{(#1)}}
\newcommand{\Cl}{\texttt{C}}
\newtheorem{theorem}{Theorem}

\theoremstyle{definition}

\crefname{figure}{Fig.}{Figs.}
\Crefname{figure}{Fig.}{Figs.}
\crefname{lemma}{Lemma}{Lemmas}
\crefname{proposition}{Prop.}{Props.}
\crefname{definition}{Def.}{Defs.}

\tikzset{circuit/.style={x=0.8mm,y=0.72mm,font=\scriptsize},
  gate/.style={draw,fill=white,minimum width=2.9mm,minimum height=2.9mm,inner sep=0pt,font=\ttfamily\tiny},
  cdot/.style={circle,fill=black,inner sep=0pt,minimum size=1.1mm},
  ctgt/.style={circle,draw,fill=black!12,inner sep=0pt,minimum size=2.2mm}}
\newcommand{\cbox}[2]{\draw[fill=black!12,rounded corners=1.5pt] (#1,-4.7) rectangle (#2,4.7);
  \draw[black!55] (#1,2.5)--(#2,2.5);\draw[black!55] (#1,-2.5)--(#2,-2.5);}

\newcommand{\wires}[2]{\foreach \y in {2.5,-2.5}{\draw[black!55] (#1,\y)--(#2,\y);}}
\newcommand{\qlabels}{\node[anchor=east] at (-2.8,2.5) {\texttt{q0}};\node[anchor=east] at (-2.8,-2.5) {\texttt{q1}};}
\newcommand{\cfbox}[2]{\draw[densely dashed,black!60] (#1,-5.8) rectangle (#2,5.8);}

\newcommand{\numCtTRedGto}{52}
\newcommand{\numCtTableCircuits}{26}
\newcommand{\numCtTableVRedOne}{44}
\newcommand{\numCtVGtoVsMcrc}{1.8}
\newcommand{\numCtVRedGto}{39}
\newcommand{\numRzRedMax}{35}
\newcommand{\numRzRedMin}{10}
\newcommand{\numTekoSmallInputs}{72}

\begin{document}

\title{Exploiting Pauli Commutation Don't-Cares for \\Global Clifford+T Optimization}
\author{\IEEEauthorblockN{Hanyu Wang, Jason Cong}
\IEEEauthorblockA{University of California, Los Angeles\\
Los Angeles, CA, USA\\
hanyuwang@g.ucla.edu, cong@cs.ucla.edu}}

\maketitle
\thispagestyle{plain}
\pagestyle{plain}
\suppressfloats[t]

\begin{abstract}

$T$-count optimization is a central problem in quantum compilation, both for reducing fault-tolerant execution costs and for understanding non-Clifford resource requirements of quantum computing.
Many existing methods exploit phase-polynomial identities but restrict optimization to commuting blocks.
Recent work on multiproduct commutation relations (MCR) exposes optimization opportunities across Clifford frames by allowing certain blocks to be reordered.
To quantitatively study the optimality gap of existing tools for global $T$ optimization (GTO), we construct TEKO, a set of $T$-optimization examples with known optima.
To our surprise, all examined methods leave significant optimality gaps when optimization requires seeing opportunities across multiple blocks.
Indeed, even MCR does not characterize general block commutation.
To resolve this, we derive an exact criterion by identifying Pauli commutation don't-cares (PCDCs).
With PCDCs, our GTO flow not only completely closes the optimality gap on the evaluated TEKO instances but also reduces $T$-count, rotation count, and space-time volume in practical applications like arithmetic and Hamiltonian simulation.

\end{abstract}

\section{Introduction}
\label{sec:intro}

Non-Clifford gates are a major cost of fault-tolerant quantum computation~\cite{fowler2012surface,horsman2012lattice}.
Each \texttt{T} gate consumes a magic state, supplied through distillation or cultivation~\cite{bravyi2005magic,litinski2019game,gidney2024cultivation}.
Reducing the \texttt{T}-count is therefore an important compilation objective, as it serves as a proxy for the physical resource cost of fault-tolerant computation.
Minimizing T count is hard in general~\cite{wetering2023hard}, and exact methods reach only small circuits~\cite{amy2013mitm,gosset2014tcount}.

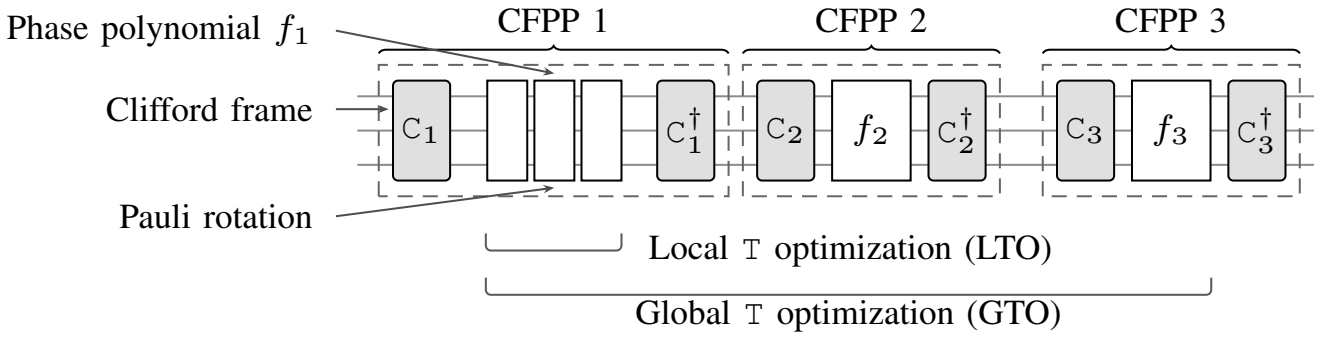
\begin{figure}[t]
\centering
\setlength{\abovecaptionskip}{2.5pt}
\resizebox{\columnwidth}{!}{%
\begin{tikzpicture}[x=1mm,y=1mm,font=\scriptsize,
  rot/.style={draw,fill=white,minimum width=2.8mm,minimum height=7mm,inner sep=0pt},
  ph/.style={draw,fill=white,minimum width=5.5mm,minimum height=7mm,inner sep=0.5pt},
  cl/.style={draw,fill=black!12,rounded corners=1pt,minimum width=4mm,minimum height=7mm,inner sep=0.4pt},
  call/.style={-{Stealth[length=2.2pt]},thin,black!70},
  span/.style={black!65,rounded corners=1pt}]
\foreach \y in {-2.4,0,2.4}{\draw[black!45] (-2,\y)--(65,\y);}
\node[cl] at (2.5,0) {$\Cl_1$};
\foreach \x in {8.5,11.8,15.1}{\node[rot] at (\x,0) {};}
\node[cl] at (21,0) {$\Cl_1^\dagger$};
\foreach \x/\i in {28/2,49/3}{
  \node[cl] at (\x,0) {$\Cl_\i$};
  \node[ph] at (\x+6,0) {$f_\i$};
  \node[cl] at (\x+12,0) {$\Cl_\i^\dagger$};
  \draw[densely dashed,black!60] (\x-3,-4.6) rectangle (\x+15,4.6);
  \draw[decorate,decoration={brace,amplitude=1.5pt}] (\x-3,5.4)--(\x+15,5.4)
    node[midway,above=1pt]{CFPP \i};
}
\draw[densely dashed,black!60] (-0.5,-4.6) rectangle (24,4.6);
\draw[decorate,decoration={brace,amplitude=1.5pt}] (-0.5,5.4)--(24,5.4)
  node[midway,above=1pt]{CFPP 1};
\node[anchor=east] at (-4,1.5) {Clifford frame};
\draw[call] (-3.5,1.5)--(0.2,1.5);
\node[anchor=east] at (-4,7) {Phase polynomial $f_1$};
\draw[call] (-3.5,7)--(11.8,4);
\node[anchor=east] at (-4,-6) {Pauli rotation};
\draw[call] (-3.5,-6)--(11.8,-4);
\draw[span] (7,-7.2)--(7,-8.4)--(16.5,-8.4)--(16.5,-7.2);
\node[anchor=west,inner sep=1pt] at (18,-8.4) {Local \texttt{T} optimization (LTO)};
\draw[span] (7,-10.3)--(7,-11.5)--(57.8,-11.5)--(57.8,-10.3);
\node[anchor=north,inner sep=0.5pt] at (32.4,-11.6) {Global \texttt{T} optimization (GTO)};
\end{tikzpicture}
}
\caption{A circuit as Clifford-framed phase polynomials (CFPPs).}
\label{fig:frames}
\vspace{-11pt}
\end{figure}

We view a Clifford+\texttt{T} circuit as a sequence of \emph{Clifford-framed phase polynomials} (CFPPs), in which the phase polynomials are expressed in different Clifford bases (\cref{fig:frames}).
Phase merging~\cite{amy2014tpar,nam2018automated,zhang2019tmerge}, Reed--Muller decoding~\cite{amy2019rm}, and phase-polynomial or tensor-based resynthesis~\cite{campbell2017unified,heyfron2019todd,ruiz2025alphatensor,vandaele2025fasttodd} exploit identities within phase polynomials to reduce \texttt{T}-count.
We call optimization within fixed CFPPs \emph{local \texttt{T} optimization} (LTO).
Even when every block is individually optimal, Clifford-frame boundaries can hide redundancies between blocks.

\emph{Global \texttt{T} optimization} (GTO) crosses these frame boundaries.
Existing cross-frame approaches include ZX-calculus~\cite{kissinger2020tcount,debeaudrap2020spider,kissinger2020pyzx}, Hadamard optimization~\cite{vandaele2024hadamard}, and Pauli-based compilation~\cite{paykin2023pcoast,martiel2022lazy}.
Recent work introduces multiproduct commutation relations (MCR) for reordering certain blocks across Clifford frames and incorporates them into the MCR Compiler (MCRC)~\cite{mori2025mcr}.
Such swaps can bring separated phase polynomials together for further optimization.
However, MCR does not characterize commutation of arbitrary blocks.

To quantify the opportunities missed by existing optimizers, we introduce TEKO, a benchmark suite that hides circuits with certified optimal \texttt{T}-counts through identity insertion.
Its constructions place redundancy within individual CFPPs and across different Clifford frames.
Our results show that resynthesis removes redundancy within blocks, while MCR exposes additional opportunities across blocks.
Nevertheless, none of the evaluated tools reaches the known optimum on any input, and substantial gaps remain.
These complementary strengths and remaining gaps motivate combining more general block reordering with phase-polynomial resynthesis.

Inspired by logic-synthesis don't-cares~\cite{bartlett1988multilevel,mishchenko2005sat}, we introduce \emph{Pauli commutation don't-cares} (PCDCs): state changes that leave the phase applied by a block unchanged.
PCDCs capture commutation between whole blocks, even when their individual rotations do not commute.
Exploiting this property, this paper implements an exact block-commutation criterion that recognizes all swaps.

By combining the PCDC test with hypergraph-guided block reordering and phase-polynomial resynthesis, our GTO framework recovers the certified optima on all TEKO instances.
On multi-step XY, Heisenberg, and Hubbard Trotter circuits~\cite{lloyd1996universal,childs2021trotter}, GTO removes \numRzRedMin{}\%--\numRzRedMax{}\% of the remaining rotations after the same-axis merging.
On standard Clifford+\texttt{T} circuits, GTO also reduces total lattice-surgery volume by \numCtVRedGto{}\% and total \texttt{T}-count by \numCtTRedGto{}\% relative to the inputs, lower than existing baselines'.

\section{Preliminaries: Clifford-Framed Phase Polynomials}
\label{sec:bg}

We consider Clifford+\texttt{T} circuits and seek to minimize their \texttt{T}-count.
The Clifford gates are generated by \texttt{H}, \texttt{S}, and \texttt{CNOT}.

\noindent\textbf{Pauli rotations.}
A signed Pauli operator is a tensor product of $\Pt{I},\Pt{X},\Pt{Y},\Pt{Z}$ with an overall sign $\pm1$.
Two Pauli operators either commute, $PQ=QP$, or anticommute, $PQ=-QP$.
For integer coefficients $k_i$ and pairwise commuting axes $P_i$, we write
\[
\left[\sum_i k_iP_i\right]
=
\exp\left(-i\frac{\pi}{8}\sum_i k_iP_i\right).
\]
In particular, $[\Pt{Z}]=e^{-i\pi/8}\texttt{T}$.
Circuit representations may omit global phases, but block commutation $UV=VU$ denotes exact equality.

\noindent\textbf{Phase polynomial.}
In a \texttt{CNOT}+\texttt{T} circuit, each \texttt{T} gate contributes a phase determined by a parity of the input bits.
The accumulated phase on input $\lvert z\rangle$ is $\omega^{f(z)}$, where $\omega=e^{i\pi/4}$ and $f\colon\Fb^r\to\Ze$ is a weighted sum of parities~\cite{amy2014tpar,amy2018graysynth}:
\[
f(z)=\sum_i k_i(a_i\cdot z)\pmod 8.
\]
Here $a_i\in\Fb^r\setminus\{0\}$ selects a nonempty subset of input bits, and $a_i\cdot z$ is their XOR.
In circuit expressions, $f$ denotes the diagonal operator that maps $\lvert z\rangle$ to $\omega^{f(z)}\lvert z\rangle$.
Implementing each term separately uses one \texttt{T} gate for each odd coefficient, as even coefficients require only Clifford gates.
LTO seeks an equivalent phase polynomial with fewer odd coefficients to reduce the \texttt{T}-count~\cite{amy2019rm,campbell2017unified,heyfron2019todd,vandaele2025fasttodd}.

\noindent\textbf{Clifford frame.}
Applying a phase polynomial in the basis defined by a Clifford $\Cl$ gives a \emph{Clifford-framed phase polynomial} (CFPP), $\Cl f\Cl^\dagger$ (\cref{fig:frames}).
Up to a global phase, a CFPP is a product of rotations about pairwise commuting Pauli axes, written $[\sum_i k_iP_i]$.
By moving all Clifford gates to one end of the circuit and updating the Pauli axes accordingly, we can express any Clifford+\texttt{T} circuit as an ordered sequence of CFPPs and a remaining Clifford operation~\cite{gottesman1998heisenberg,aaronson2004tableau,bravyi2016pbc,litinski2019game}.
\section{Limitation of Local Optimization}
\label{sec:examples}
\label{sec:levels}
\label{sec:nonlocal}

LTO can jointly optimize adjacent CFPPs expressed in different Clifford frames. When all their Pauli axes commute pairwise, the blocks admit a common Clifford frame and can be fused into one CFPP.
In the circuit below, $[\Pt{XI}]$ and $[\Pt{XI}+\Pt{IX}]$ combine into $[2\,\Pt{XI}+\Pt{IX}]$, reducing three \texttt{T} gates to one.
\begin{center}
\begin{tikzpicture}[circuit]
\wires{-2.5}{43.5}\qlabels
\cbox{0.4}{5.6}\node[gate] at (3,2.5) {H};\node[gate] at (9.5,2.5) {T};\cbox{13.4}{18.6}\node[gate] at (16,2.5) {H};\cfbox{-0.4}{19.4}
\cbox{22.4}{27.6}\node[gate] at (25,2.5) {H};\node[gate] at (25,-2.5) {H};
\node[gate] at (31.5,2.5) {T};\node[gate] at (31.5,-2.5) {T};
\cbox{35.4}{40.6}\node[gate] at (38,2.5) {H};\node[gate] at (38,-2.5) {H};\cfbox{21.6}{41.4}
\node at (9.5,9) {$\Cl_1f_1\Cl_1^\dagger$};\node at (31.5,9) {$\Cl_2f_2\Cl_2^\dagger$};
\node at (9.5,-9.4) {\tiny$[\texttt{XI}]$};\node at (31.5,-9.4) {\tiny$[\texttt{XI}{+}\texttt{IX}]$};
\draw[-{Stealth[length=3pt]},line width=0.4pt] (36mm,0)--(52mm,0);
\node[font=\tiny,anchor=south] at (44mm,1mm) {$\Pt{XI}\,\Pt{IX}=\Pt{IX}\,\Pt{XI}$};
\begin{scope}[xshift=55mm]
\wires{-2.5}{21.5}
\cbox{0.4}{5.6}\node[gate] at (3,2.5) {H};\node[gate] at (3,-2.5) {H};
\node[gate] at (9.5,2.5) {S};\node[gate] at (9.5,-2.5) {T};
\cbox{13.4}{18.6}\node[gate] at (16,2.5) {H};\node[gate] at (16,-2.5) {H};\cfbox{-0.4}{19.4}
\node at (9.5,9) {$\Cl_2f\Cl_2^\dagger$};
\node at (9.5,-9.4) {\tiny$[2\,\texttt{XI}{+}\texttt{IX}]$};
\end{scope}
\end{tikzpicture}
\end{center}
\noindent\begin{minipage}[c]{\dimexpr\columnwidth-35mm\relax}
In contrast, $\Pt{XI}$ anticommutes with $\Pt{ZI}$ in the pair on the right, preventing the two blocks from being combined into one CFPP by ordinary commutation.
\end{minipage}\hfill
\begin{minipage}[c]{33mm}
\centering
\begin{tikzpicture}[circuit]
\wires{-2.5}{31.5}\qlabels
\node[gate] at (3.5,2.5) {T};\node[gate] at (3.5,-2.5) {T};\cfbox{0}{7}
\cbox{10.4}{15.6}\node[gate] at (13,2.5) {H};\node[gate] at (19.5,2.5) {T};\cbox{23.4}{28.6}\node[gate] at (26,2.5) {H};\cfbox{9.6}{29.4}
\node at (3.5,9) {$f_1$};\node at (19.5,9) {$\Cl f_2\Cl^\dagger$};
\node at (3.5,-9.4) {\tiny$[\texttt{ZI}{+}\texttt{IZ}]$};\node at (19.5,-9.4) {\tiny$[\texttt{XI}]$};
\end{tikzpicture}
\end{minipage}\par

Even if LTO makes every CFPP individually optimal, the circuit as a whole may still admit further \texttt{T}-count reductions. GTO seeks these reductions across CFPP boundaries.
The left circuit below contains six \texttt{T} gates in three individually optimal CFPPs: $f_1=[\Pt{ZI}+\Pt{IZ}]$, $\Cl f_2\Cl^\dagger=[\Pt{XX}+\Pt{YY}]$, and $-f_1$.
The inverse phases are separated by one CFPP, whose rotations anticommute with every rotation of either outer block.
Independent resynthesis and ordinary commutation therefore leave all six \texttt{T} gates.
\begin{center}
\begin{tikzpicture}[x=1mm,y=1mm,font=\scriptsize,
  sdot/.style={circle,fill=black,inner sep=0pt,minimum size=1.1mm},
  stgt/.style={circle,draw,fill=black!12,inner sep=0pt,minimum size=2.2mm},
  mg/.style={draw,fill=white,minimum width=2.9mm,minimum height=2.9mm,inner sep=0pt,font=\ttfamily\tiny}]
\newcommand{\mcx}[1]{\draw (#1,1.8)--(#1,-2.9);\node[sdot] at (#1,1.8) {};\node[stgt] at (#1,-1.8) {};\draw (#1-1.1,-1.8)--(#1+1.1,-1.8);\draw (#1,-0.7)--(#1,-2.9);}
\newcommand{\mframe}[1]{\draw[fill=black!12,rounded corners=1.5pt] (#1,-3.6) rectangle (#1+10.4,3.6);
  \draw[black!55] (#1,1.8)--(#1+10.4,1.8);\draw[black!55] (#1,-1.8)--(#1+10.4,-1.8);
  \mcx{#1+1.8}\node[mg] at (#1+5.2,1.8) {H};\mcx{#1+8.6}}
\foreach \y in {1.8,-1.8}{\draw[black!55] (-1.5,\y)--(43.3,\y);}
\node[anchor=east] at (-1.8,1.8) {\texttt{q0}};\node[anchor=east] at (-1.8,-1.8) {\texttt{q1}};
\node[mg] at (2.6,1.8) {T};\node[mg] at (2.6,-1.8) {T};\draw[densely dashed,black!60] (0,-4.6) rectangle (5.2,4.6);
\mframe{7.8}\node[mg] at (20.8,1.8) {T};\node[mg] at (20.8,-1.8) {T$^\dagger$};\mframe{23.4}
\draw[densely dashed,black!60] (7,-4.6) rectangle (34.6,4.6);
\node[mg] at (39.2,1.8) {T$^\dagger$};\node[mg] at (39.2,-1.8) {T$^\dagger$};\draw[densely dashed,black!60] (36.6,-4.6) rectangle (41.8,4.6);
\node at (2.6,6.6) {$f_1$};\node at (20.8,6.6) {$\Cl f_2\Cl^\dagger$};\node at (39.2,6.6) {$-f_1$};
\node at (2.6,-6.8) {\tiny$[\texttt{ZI}{+}\texttt{IZ}]$};\node at (20.8,-6.8) {\tiny$[\texttt{XX}{+}\texttt{YY}]$};\node at (39.2,-6.8) {\tiny$[-\texttt{ZI}{-}\texttt{IZ}]$};
\draw[-{Stealth[length=5pt]},line width=1.2pt] (44.4mm,0)--(49.4mm,0);
\begin{scope}[xshift=52mm]
\foreach \y in {1.8,-1.8}{\draw[black!55] (-1.5,\y)--(29.3,\y);}
\mframe{0.8}\node[mg] at (13.8,1.8) {T};\node[mg] at (13.8,-1.8) {T$^\dagger$};\mframe{16.4}
\draw[densely dashed,black!60] (0,-4.6) rectangle (27.6,4.6);
\node at (13.8,6.6) {$\Cl f_2\Cl^\dagger$};
\node at (13.8,-6.8) {\tiny$[\texttt{XX}{+}\texttt{YY}]$};
\end{scope}
\end{tikzpicture}
\end{center}

Nevertheless, the first two CFPPs commute as whole operators.
Swapping them brings $f_1$ next to its inverse, exposing a cancellation within one CFPP and leaving two \texttt{T} gates, as shown on the right.
This is a GTO opportunity that optimizers restricted to LTO and ordinary commutation cannot exploit.
Moreover, with several intervening CFPPs, GTO may require successive legal block swaps to bring separated phases together for LTO.
Therefore, the challenge for GTO is to recognize legal swaps of more general CFPPs and use them to expose further reductions.

\section{Optimality Study of Existing Tools}
\label{sec:study}

To assess how well existing tools exploit the block-reordering opportunities in \cref{sec:examples}, we measure how far their outputs remain from optimal.
Known optimal \texttt{T}-counts provide a reference for quantifying the redundancy left after optimization.
We therefore construct TEKO, a benchmark suite that hides redundancy within and across CFPPs while preserving certified optima.

\subsection{TEKO: \texttt{T} optimization examples with known optimum}
\label{sec:teko-def}

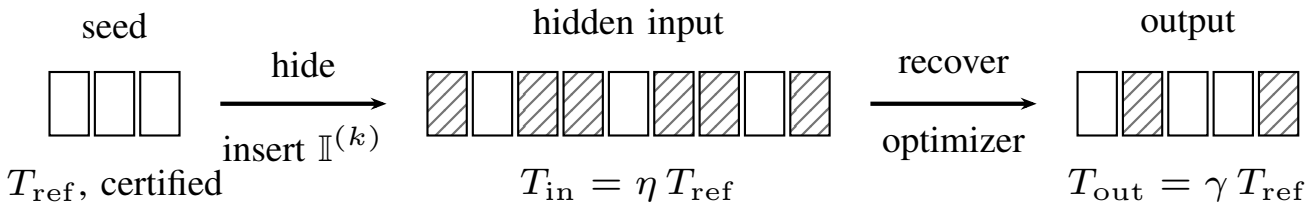
\begin{figure}[!ht]
\centering
\begin{tikzpicture}[x=1mm,y=1mm,font=\scriptsize,
  s/.style={draw,fill=white,minimum width=2.6mm,minimum height=4.2mm,inner sep=0pt},
  h/.style={draw,pattern=north east lines,pattern color=black!55,minimum width=2.6mm,minimum height=4.2mm,inner sep=0pt},
  ar/.style={-{Stealth[length=3pt]},thick}]
\foreach \x in {0,3,6}{\node[s] at (\x,0) {};}
\node at (3,5.2) {seed};\node at (3,-5.4) {$T_{\mathrm{ref}}$, certified};
\draw[ar] (10,0)--(21,0);\node at (15.5,2.6) {hide};\node at (15.5,-2.6) {insert $\Id{k}$};
\foreach \x/\k in {25/h,28/s,31/h,34/h,37/s,40/h,43/h,46/s,49/h}{\node[\k] at (\x,0) {};}
\node at (37,5.2) {hidden input};\node at (37,-5.4) {$T_{\mathrm{in}}=\eta\,T_{\mathrm{ref}}$};
\draw[ar] (53,0)--(64,0);\node at (58.5,2.6) {recover};\node at (58.5,-2.6) {optimizer};
\foreach \x/\k in {68/s,71/h,74/s,77/s,80/h}{\node[\k] at (\x,0) {};}
\node at (74,5.2) {output};\node at (74,-5.4) {$T_{\mathrm{out}}=\gamma\,T_{\mathrm{ref}}$};
\end{tikzpicture}
\caption{The optimality study: seed, hide, recover.}
\label{fig:study}
\end{figure}

Following the known-optimum benchmarking methodology~\cite{tan2021queko}, TEKO uses \emph{seed--hide--recover} unoptimization~\cite{mori2025unopt,mori2025mcr} (\cref{fig:study}).

\noindent\textbf{Seed.}
We use one \texttt{T} gate on each of $n$ qubits, with $n$ ranging from four to ten.
Stabilizer nullity certifies its optimum $T_{\mathrm{ref}}=n$, even with free Clifford operations, stabilizer ancillas, Pauli measurements, and classical feedforward~\cite{beverland2020lower}.
The seed forms a single CFPP, so hiding introduces all non-local redundancies.

\noindent\textbf{Hide.}
Identity insertion preserves the unitary and its optimum while increasing the input count to $T_{\mathrm{in}}$.
We use three constructions, distinguished by how they hide redundancy within and between CFPPs.

\noindent\textbf{$\Id{0}$: within one CFPP.}
For any $k$ out of $n$ qubits, $4\le k\le n$, a phase polynomial containing all $2^k-1$ nonzero \texttt{Z} parities with unit coefficients implements the identity.
For any nonzero $z\in\Fb^k$, exactly $2^{k-1}$ parities equal $1$, so the total phase angle is $(\pi/4)2^{k-1}=2\pi\,2^{k-4}$.
The zero input accumulates no phase.
An example with $k=4$, giving the $15$-rotation identity, is displayed below.
We place identities on random qubits, conjugate them by random Cliffords, and insert them at random positions.

\begin{center}
\begin{tikzpicture}[x=1mm,y=1mm,font=\scriptsize,
  sg/.style={draw,fill=white,minimum width=2.1mm,minimum height=2.1mm,inner sep=0pt,font=\ttfamily\tiny},
  sdot/.style={circle,fill=black,inner sep=0pt,minimum size=0.9mm},
  stgt/.style={circle,draw,fill=white,inner sep=0pt,minimum size=1.5mm},
  mg/.style={draw,fill=white,minimum width=2.9mm,minimum height=2.9mm,inner sep=0pt,font=\ttfamily\tiny},
  lv/.style={{Stealth[length=3pt]}-{Stealth[length=3pt]},rounded corners=2.5pt},
  lb/.style={fill=white,inner sep=1.2pt},
  ph/.style={draw,fill=white,minimum width=8mm,minimum height=6mm,inner sep=1pt}]
\node[anchor=east,inner sep=1pt] at (-2.5,0) {$\Id{0}=$};
\foreach \y in {3.6,1.2,-1.2,-3.6}{\draw[black!45] (-1.5,\y)--(73.0+1.5,\y);}
\node[sg] at (1.5,-3.6) {T};
\draw (4.0,3.6)--(4.0,-4.35);\node[sdot] at (4.0,3.6) {};\node[stgt] at (4.0,-3.6) {};\draw (3.25,-3.6)--(4.75,-3.6);\draw (4.0,-4.35)--(4.0,-2.85);
\node[sg] at (6.5,-3.6) {T};
\draw (9.0,1.2)--(9.0,-4.35);\node[sdot] at (9.0,1.2) {};\node[stgt] at (9.0,-3.6) {};\draw (8.25,-3.6)--(9.75,-3.6);\draw (9.0,-4.35)--(9.0,-2.85);
\node[sg] at (11.5,-3.6) {T};
\draw (14.0,3.6)--(14.0,-4.35);\node[sdot] at (14.0,3.6) {};\node[stgt] at (14.0,-3.6) {};\draw (13.25,-3.6)--(14.75,-3.6);\draw (14.0,-4.35)--(14.0,-2.85);
\node[sg] at (16.5,-3.6) {T};
\draw (19.0,-1.2)--(19.0,-4.35);\node[sdot] at (19.0,-1.2) {};\node[stgt] at (19.0,-3.6) {};\draw (18.25,-3.6)--(19.75,-3.6);\draw (19.0,-4.35)--(19.0,-2.85);
\node[sg] at (21.5,-3.6) {T};
\draw (24.0,3.6)--(24.0,-4.35);\node[sdot] at (24.0,3.6) {};\node[stgt] at (24.0,-3.6) {};\draw (23.25,-3.6)--(24.75,-3.6);\draw (24.0,-4.35)--(24.0,-2.85);
\node[sg] at (26.5,-3.6) {T};
\draw (29.0,1.2)--(29.0,-4.35);\node[sdot] at (29.0,1.2) {};\node[stgt] at (29.0,-3.6) {};\draw (28.25,-3.6)--(29.75,-3.6);\draw (29.0,-4.35)--(29.0,-2.85);
\node[sg] at (31.5,-3.6) {T};
\draw (34.0,3.6)--(34.0,-4.35);\node[sdot] at (34.0,3.6) {};\node[stgt] at (34.0,-3.6) {};\draw (33.25,-3.6)--(34.75,-3.6);\draw (34.0,-4.35)--(34.0,-2.85);
\node[sg] at (36.5,-3.6) {T};
\draw (39.0,-1.2)--(39.0,-4.35);\node[sdot] at (39.0,-1.2) {};\node[stgt] at (39.0,-3.6) {};\draw (38.25,-3.6)--(39.75,-3.6);\draw (39.0,-4.35)--(39.0,-2.85);
\node[sg] at (41.5,-1.2) {T};
\draw (44.0,3.6)--(44.0,-1.95);\node[sdot] at (44.0,3.6) {};\node[stgt] at (44.0,-1.2) {};\draw (43.25,-1.2)--(44.75,-1.2);\draw (44.0,-1.95)--(44.0,-0.44999999999999996);
\node[sg] at (46.5,-1.2) {T};
\draw (49.0,1.2)--(49.0,-1.95);\node[sdot] at (49.0,1.2) {};\node[stgt] at (49.0,-1.2) {};\draw (48.25,-1.2)--(49.75,-1.2);\draw (49.0,-1.95)--(49.0,-0.44999999999999996);
\node[sg] at (51.5,-1.2) {T};
\draw (54.0,3.6)--(54.0,-1.95);\node[sdot] at (54.0,3.6) {};\node[stgt] at (54.0,-1.2) {};\draw (53.25,-1.2)--(54.75,-1.2);\draw (54.0,-1.95)--(54.0,-0.44999999999999996);
\node[sg] at (56.5,-1.2) {T};
\draw (59.0,1.2)--(59.0,-1.95);\node[sdot] at (59.0,1.2) {};\node[stgt] at (59.0,-1.2) {};\draw (58.25,-1.2)--(59.75,-1.2);\draw (59.0,-1.95)--(59.0,-0.44999999999999996);
\node[sg] at (61.5,1.2) {T};
\draw (64.0,3.6)--(64.0,0.44999999999999996);\node[sdot] at (64.0,3.6) {};\node[stgt] at (64.0,1.2) {};\draw (63.25,1.2)--(64.75,1.2);\draw (64.0,0.44999999999999996)--(64.0,1.95);
\node[sg] at (66.5,1.2) {T};
\draw (69.0,3.6)--(69.0,0.44999999999999996);\node[sdot] at (69.0,3.6) {};\node[stgt] at (69.0,1.2) {};\draw (68.25,1.2)--(69.75,1.2);\draw (69.0,0.44999999999999996)--(69.0,1.95);
\node[sg] at (71.5,3.6) {T};
\draw[densely dashed,black!60] (-0.3,-5.6) rectangle (73.0,5.6);
\end{tikzpicture}
\end{center}

We also prepend pairs of a rotation and its inverse to every input, choosing a distinct axis for each pair.
These merge identities add redundancy removable by same-axis merging. 

\noindent\textbf{$\Id{1}$: across one CFPP.}
We insert framed parity identities followed by framed commutator identities $UVU^{-1}V^{-1}$, where $U$ and $V$ commute as blocks.
A two-qubit identity is shown below.

\begin{center}
\begin{tikzpicture}[x=1mm,y=1mm,font=\scriptsize,
  sg/.style={draw,fill=white,minimum width=2.1mm,minimum height=2.1mm,inner sep=0pt,font=\ttfamily\tiny},
  sdot/.style={circle,fill=black,inner sep=0pt,minimum size=0.9mm},
  stgt/.style={circle,draw,fill=white,inner sep=0pt,minimum size=1.5mm},
  mg/.style={draw,fill=white,minimum width=2.9mm,minimum height=2.9mm,inner sep=0pt,font=\ttfamily\tiny},
  lv/.style={{Stealth[length=3pt]}-{Stealth[length=3pt]},rounded corners=2.5pt},
  lb/.style={fill=white,inner sep=1.2pt},
  ph/.style={draw,fill=white,minimum width=8mm,minimum height=6mm,inner sep=1pt}]
\node[anchor=east,inner sep=1pt] at (-2.5,0) {$\Id{1}=$};
\begin{scope}
\newcommand{\mcx}[1]{\draw (#1,1.8)--(#1,-2.9);\node[sdot,minimum size=1.1mm] at (#1,1.8) {};\node[stgt,fill=black!12,minimum size=2.2mm] at (#1,-1.8) {};\draw (#1-1.1,-1.8)--(#1+1.1,-1.8);\draw (#1,-0.7)--(#1,-2.9);}
\newcommand{\mframe}[1]{\draw[fill=black!12,rounded corners=1.5pt] (#1,-3.6) rectangle (#1+10.4,3.6);
  \draw[black!55] (#1,1.8)--(#1+10.4,1.8);\draw[black!55] (#1,-1.8)--(#1+10.4,-1.8);
  \mcx{#1+1.8}\node[mg] at (#1+5.2,1.8) {H};\mcx{#1+8.6}}
\foreach \y in {1.8,-1.8}{\draw[black!55] (-1.5,\y)--(76,\y);}
\node[mg] at (2.6,1.8) {T};\node[mg] at (2.6,-1.8) {T};\draw[densely dashed,black!60] (0,-4.6) rectangle (5.2,4.6);
\mframe{7.8}\node[mg] at (20.8,1.8) {T};\node[mg] at (20.8,-1.8) {T$^\dagger$};\mframe{23.4}
\draw[densely dashed,black!60] (7,-4.6) rectangle (34.6,4.6);
\node[mg] at (39,1.8) {T$^\dagger$};\node[mg] at (39,-1.8) {T$^\dagger$};\draw[densely dashed,black!60] (36.4,-4.6) rectangle (41.6,4.6);
\mframe{44.2}\node[mg] at (57.2,1.8) {T$^\dagger$};\node[mg] at (57.2,-1.8) {T};\mframe{59.8}
\draw[densely dashed,black!60] (43.4,-4.6) rectangle (71,4.6);
\node at (2.6,6.6) {$f_1$};\node at (20.8,6.6) {$\Cl f_2\Cl^\dagger$};\node at (39,6.6) {$-f_1$};\node at (57.2,6.6) {$\Cl(-f_2)\Cl^\dagger$};
\end{scope}
\end{tikzpicture}
\end{center}

A general construction gives a family on $2k$ qubits for $3\le k\le\lfloor n/2\rfloor$.
It uses $2^k$ rotations in $U$ and four in $V$, giving $2^{k+1}+8$ \texttt{T} rotations in the identity.
Although their axes anticommute across the two blocks, phase periodicity makes the blocks commute.

\noindent\textbf{$\Id{+}$: across multiple CFPPs.}
We insert framed parity and commutator identities, mixing after each commutator insertion by sliding individual rotations past rotations with which they commute.
This preserves the unitary but can disperse an identity's rotations across several CFPPs, so exposing its cancellations may require successive block swaps and regrouping.
The sketch below illustrates this increased separation.

\begin{center}
\begin{tikzpicture}[x=1mm,y=1mm,font=\scriptsize,
  sg/.style={draw,fill=white,minimum width=2.1mm,minimum height=2.1mm,inner sep=0pt,font=\ttfamily\tiny},
  sdot/.style={circle,fill=black,inner sep=0pt,minimum size=0.9mm},
  stgt/.style={circle,draw,fill=white,inner sep=0pt,minimum size=1.5mm},
  mg/.style={draw,fill=white,minimum width=2.9mm,minimum height=2.9mm,inner sep=0pt,font=\ttfamily\tiny},
  lv/.style={{Stealth[length=3pt]}-{Stealth[length=3pt]},rounded corners=2.5pt},
  lb/.style={fill=white,inner sep=1.2pt},
  ph/.style={draw,fill=white,minimum width=8mm,minimum height=6mm,inner sep=1pt}]
\node[anchor=east,inner sep=1pt] at (-2.5,0) {$\Id{+}:$};
\begin{scope}
\newcommand{\mcx}[1]{\draw (#1,1.8)--(#1,-2.9);\node[sdot,minimum size=1.1mm] at (#1,1.8) {};\node[stgt,fill=black!12,minimum size=2.2mm] at (#1,-1.8) {};\draw (#1-1.1,-1.8)--(#1+1.1,-1.8);\draw (#1,-0.7)--(#1,-2.9);}
\newcommand{\mframe}[1]{\draw[fill=black!12,rounded corners=1.5pt] (#1,-3.6) rectangle (#1+10.4,3.6);
  \draw[black!55] (#1,1.8)--(#1+10.4,1.8);\draw[black!55] (#1,-1.8)--(#1+10.4,-1.8);
  \mcx{#1+1.8}\node[mg] at (#1+5.2,1.8) {H};\mcx{#1+8.6}}
\foreach \y in {1.8,-1.8}{\draw[black!55] (-1.5,\y)--(9,\y);\draw[black!55] (17,\y)--(70,\y);}
\node[mg] at (2.6,1.8) {T};\node[mg] at (2.6,-1.8) {T};\draw[densely dashed,black!60] (0,-4.6) rectangle (5.2,4.6);
\node at (13,0) {$\cdots$};
\node[mg,draw=black!45,text=black!45,densely dashed] at (23,1.8) {T$^\dagger$};\node[mg,draw=black!45,text=black!45,densely dashed] at (23,-1.8) {T$^\dagger$};
\draw[densely dashed,black!35] (20.4,-4.6) rectangle (25.6,4.6);
\mframe{29.6}\node[mg] at (42.6,1.8) {T};\node[mg] at (42.6,-1.8) {T$^\dagger$};\mframe{45.2}
\draw[densely dashed,black!60] (28.8,-4.6) rectangle (56.4,4.6);
\node[mg] at (62,1.8) {T$^\dagger$};\node[mg] at (62,-1.8) {T$^\dagger$};\draw[densely dashed,black!60] (59.4,-4.6) rectangle (64.6,4.6);
\node at (2.6,6.6) {$f$};\node at (23,6.6) {\textcolor{black!45}{$-f$}};\node at (42.6,6.6) {$g$};\node at (62,6.6) {$-f$};
\draw[-{Stealth[length=3pt]},rounded corners=2.5pt] (23,-5.2)--(23,-8)--(62,-8)--(62,-5.2);
\node[lb] at (42.6,-8) {$\Id{k}\rightarrow\Id{k+1}$};
\end{scope}
\end{tikzpicture}
\end{center}

\noindent\textbf{Recover.}
For an optimized output with $T_{\mathrm{out}}$ \texttt{T} gates, we measure input \emph{redundancy} $\eta=T_{\mathrm{in}}/T_{\mathrm{ref}}$ and output \emph{optimality gap} $\gamma=T_{\mathrm{out}}/T_{\mathrm{ref}}$.
Thus, $\gamma=1$ certifies an optimal output, whereas $\gamma=\eta$ means no net \texttt{T}-count reduction. To mitigate the randomness, we hide each seed six times using different identities.

In sum, TEKO uses a seed with optimum $T_{\mathrm{ref}}=n$, separates redundancy within and across CFPPs, and includes commutator identities beyond four-rotation MCR.
Meanwhile, Mori et al.~\cite{mori2025mcr} use a single Pauli-rotation seed with optimum $1$ and introduce redundancy using MCR-based insertions and swaps.
As a result, our design exposes complementary resynthesis and commutation failures that the MCR benchmark does not isolate.

\subsection{Limitations of existing optimizers}
\label{sec:hard}

\begin{figure}[t]
\centering
\includegraphics[width=\columnwidth]{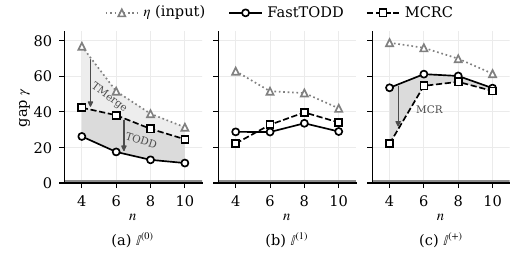}
\caption{Optimality gaps on the TEKO suite.}
\label{fig:gap}
\end{figure}

We select two complementary baselines: FastTODD as a leading phase-polynomial optimizer~\cite{vandaele2025fasttodd}, and MCRC for its ability to exploit block commutation across Clifford frames~\cite{mori2025mcr}.
\Cref{fig:gap} compares them using FastTODD with Hadamard optimization~\cite{vandaele2024hadamard} and no ancilla gadgets.
A more comprehensive comparison is presented in \cref{sec:teko}.

Both optimizers leave large optimality gaps: their geometric means are $30.1$ for FastTODD and $35.4$ for MCRC.
Separating the results into three classes (\cref{fig:gap}) reveals complementary failure modes.
On $\Id{0}$, FastTODD's phase-polynomial resynthesis substantially outperforms MCRC's predominantly same-axis merging (TMerge), which cannot eliminate the distinct-parity identity in \cref{sec:teko-def}.
On $\Id{1}$ and $\Id{+}$, FastTODD lacks the block swaps needed to bring separated phases together for resynthesis.
MCRC enables some such swaps, but its advantage on $\Id{+}$ diminishes as $n$ grows, consistent with its restriction to four-rotation patterns that do not cover general block commutation.
These limitations motivate combining phase-polynomial resynthesis with a more general commutation test.

\section{Global \texttt{T} Optimization}
\label{sec:sparsity}

The optimality study motivates GTO through swaps that bring separated phase polynomials together for LTO.
The question is when two blocks can be swapped even though some of their individual rotations anticommute.
To answer this question, we introduce an exact block-commutation criterion based on PCDCs that subsumes ordinary pairwise commutation and MCR and recognizes swaps beyond both.

For example, consider the following two CFPPs:
\begin{align}
U &= [\Pt{ZII}+\Pt{ZIZ}+\Pt{IZI}+\Pt{IZZ}],\\
V &= [\Pt{XII}-\Pt{XIZ}+\Pt{XXI}-\Pt{XXZ}].
\end{align}
Some of their rotations commute, such as $\Pt{IZI}$ and
$\Pt{XII}$, while others anticommute, such as $\Pt{ZII}$
and $\Pt{XII}$.
Ordinary pairwise commutation therefore cannot swap these
blocks, and the pair does not fit the four-rotation MCR
pattern~\cite{mori2025mcr} either.

\subsection{Relaxing commutation rules using don't-cares}
\label{sec:relax}

Our approach is inspired by controllability don't-cares in logic synthesis~\cite{bartlett1988multilevel,mishchenko2005sat}.
As illustrated in \cref{fig:cdc}(a), the branches $p=c\land x$ and $r=\bar c\land y$ cannot both be $1$, so $F=p\land r=0$.
The unreachable input $(p,r)=(1,1)$ is a controllability don't-care of the final gate.

\usetikzlibrary{backgrounds}
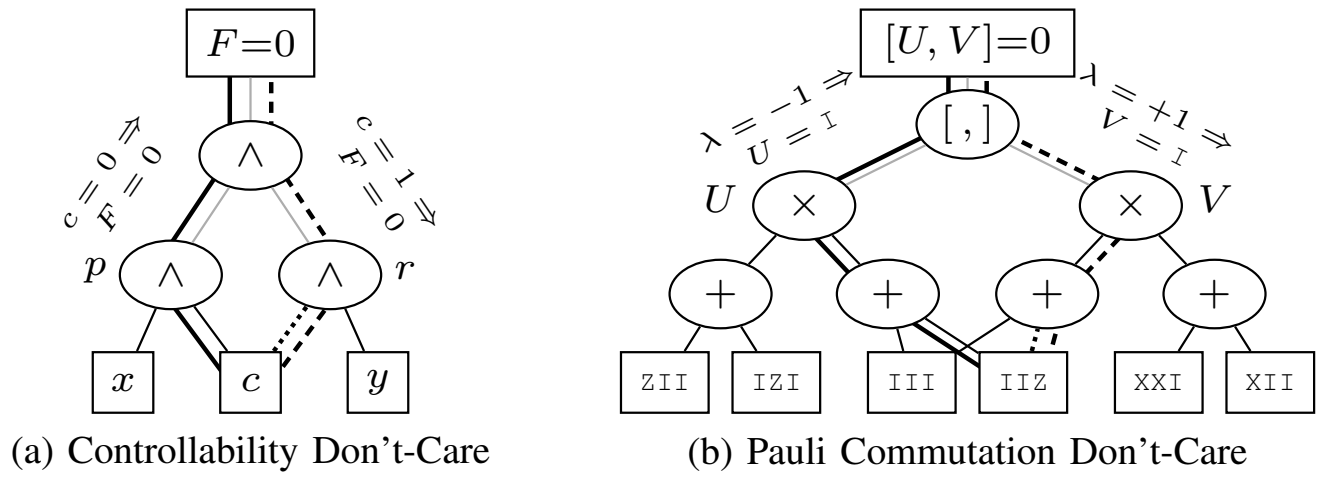
\begin{figure}[t]
\centering
\resizebox{\columnwidth}{!}{%
\begin{tikzpicture}[x=1mm,y=0.75mm,font=\scriptsize,
  an/.style={ellipse,draw,fill=white,inner sep=0pt,minimum width=6.4mm,minimum height=4.3mm},
  rm/.style={an},
  pio/.style={draw,fill=white,inner sep=0pt,minimum width=3.8mm,minimum height=3.8mm},
  pax/.style={draw,fill=white,inner sep=0pt,minimum width=5.5mm,minimum height=3.8mm,font=\ttfamily\tiny},
  cpl/.style={densely dotted,line width=0.8pt},
  trace0/.style={line width=0.8pt,rounded corners=1.2mm},
  trace1/.style={line width=0.8pt,dash pattern=on 2pt off 1.5pt,rounded corners=1.2mm}]
\node[pio] (x) at (-8,0) {$x$};\node[pio] (c) at (0,0) {$c$};\node[pio] (y) at (8,0) {$y$};
\node[an] (p) at (-5,9) {$\land$};\node[an] (r) at (5,9) {$\land$};
\node[rm] (t) at (0,19) {$\land$};\node[pio,minimum width=8mm,minimum height=4.2mm] (F) at (0,28.4) {$F{=}0$};
\draw (x)--(p);\draw (c)--(p);\draw[cpl] (c)--(r);\draw (y)--(r);
\draw[black!32] (p)--(t);\draw[black!32] (r)--(t);\draw[black!32] (t)--(F);
\begin{scope}[on background layer]
\draw[trace0] ([xshift=-1.3mm]c.center) -- ([xshift=-1.3mm]p.center)
  -- ([xshift=-1.3mm]t.center) -- ([xshift=-1.3mm]F.center);
\draw[trace1] ([xshift=1.3mm]c.center) -- ([xshift=1.3mm]r.center)
  -- ([xshift=1.3mm]t.center) -- ([xshift=1.3mm]F.center);
\end{scope}
\node[font=\tiny,rotate=56,align=center,inner sep=0.2pt] at (-8.5,17) {$c=0\Rightarrow$\\$F=0$};
\node[font=\tiny,rotate=-56,align=center,inner sep=0.2pt] at (8.5,17) {$c=1\Rightarrow$\\$F=0$};
\node[anchor=east,inner sep=1pt] at (-8.6,9.4) {$p$};\node[anchor=west,inner sep=1pt] at (8.6,9.4) {$r$};
\node at (0,-6) {(a) Controllability Don't-Care};
\begin{scope}[xshift=26mm]
\foreach \n/\x/\t in {gz/0/ZII,gi/7/IZI,go/15.5/III,ge/22.5/IIZ,gx/31/XXI,gy/38/XII}{\node[pax] (\n) at (\x,0) {\t};}
\node[an] (su) at (3.5,7.4) {$+$};\node[an] (eu) at (14,7.4) {$+$};
\node[an] (ev) at (24,7.4) {$+$};\node[an] (sv) at (34.5,7.4) {$+$};
\node[an] (u) at (8.75,14.8) {$\times$};\node[an] (v) at (29.25,14.8) {$\times$};
\node[rm] (k) at (19,21.6) {$[\,,]$};\node[pio,minimum width=13.4mm,minimum height=4.2mm] (o) at (19,28.4) {$[U,V]{=}0$};
\draw (gz)--(su);\draw (gi)--(su);\draw (go)--(eu);\draw (go)--(ev);\draw (ge)--(eu);\draw[cpl] (ge)--(ev);\draw (gx)--(sv);\draw (gy)--(sv);
\draw (su)--(u);\draw (eu)--(u);\draw (ev)--(v);\draw (sv)--(v);
\draw[black!32] (u)--(k);\draw[black!32] (v)--(k);\draw[black!32] (k)--(o);
\begin{scope}[on background layer]
\draw[trace0] ([xshift=-1.2mm]ge.center) -- ([xshift=-1.2mm]eu.center)
  -- ([xshift=-1.2mm]u.center) -- ([xshift=-1.2mm]k.center) -- ([xshift=-1.2mm]o.center);
\draw[trace1] ([xshift=1.2mm]ge.center) -- ([xshift=1.2mm]ev.center)
  -- ([xshift=1.2mm]v.center) -- ([xshift=1.2mm]k.center) -- ([xshift=1.2mm]o.center);
\end{scope}
\node[font=\tiny,rotate=26.5,align=center,inner sep=0.2pt] at (7.5,21.8) {$\lambda=-1\Rightarrow$\\$U=\Pt{I}$};
\node[font=\tiny,rotate=-26.5,align=center,inner sep=0.2pt] at (30.5,21.8) {$\lambda=+1\Rightarrow$\\$V=\Pt{I}$};
\node[anchor=east,inner sep=1pt] at (5,15.4) {$U$};\node[anchor=west,inner sep=1pt] at (33,15.4) {$V$};
\node at (19,-6) {(b) Pauli Commutation Don't-Care};
\end{scope}
\end{tikzpicture}
}
\caption{Conditional invariance.
Dotted edges negate signals.
The solid and dashed tracks show the complementary cases.
In (b), $\lambda$ is the eigenvalue of $\Pt{IIZ}$, preserved by both blocks.}
\label{fig:cdc}
\end{figure}

Following the same logic in \cref{fig:cdc}(b), we can prove that the CFPPs $U$ and $V$ above commute.
Since $\Pt{IIZ}$ commutes with every axis in both blocks, it lies in their common Pauli center and its eigenvalue $\lambda=(-1)^{q_2}$ is preserved.
On the first two qubits, the terms cancel as follows:
\begin{align*}
q_2=0\;(\lambda=+1)&\quad\Longrightarrow\quad V=[\Pt{XI}-\Pt{XI}+\Pt{XX}-\Pt{XX}]=\Pt{I},\\
q_2=1\;(\lambda=-1)&\quad\Longrightarrow\quad U=[\Pt{ZI}-\Pt{ZI}+\Pt{IZ}-\Pt{IZ}]=\Pt{I}.
\end{align*}
These complementary conditions mirror the controllability don't-care in \cref{fig:cdc}(a): for either eigenvalue, $U$ and $V$ cannot both act nontrivially.
One block is the identity for either preserved eigenvalue, so $UV=VU$.
The sum and product nodes in \cref{fig:cdc}(b) operate on the Pauli expressions inside the rotation brackets.

The controllability-don't-care analogy in this example gives an oversimplified picture of block commutation.
Indeed, classical reachability conditions alone are neither sufficient nor necessary.
They are not sufficient because they do not ensure that both blocks preserve the conditioning eigenvalue, as the common Pauli center guarantees here.
They are not necessary because one block may mix states assigned equal phases by the other even when neither is the identity.

To formulate an exact commutation criterion, we therefore go beyond classical reachability and define \emph{Pauli commutation don't-cares} (PCDCs) as phase-preserving state changes.

Generalizing the role of $\Pt{IIZ}$, we identify $\kappa$ independent Pauli operators in the blocks' common center.
Fixing their eigenvalues gives $2^\kappa$ cases in which to test commutation.
Let $\lambda\in\{\pm1\}^\kappa$ denote an eigenvalue assignment, and let $U_\lambda,V_\lambda$ be the blocks restricted to that assignment.

For each assignment, we express the remaining action on $\rho$ qubits in a common Clifford basis.
The axes of $U$ then contain only $\Pt{Z}$ factors, while those of $V$ contain only $\Pt{X}$ factors.
Since Hadamard gates exchange $\Pt{Z}$ and $\Pt{X}$, we obtain
\[
U_\lambda=\operatorname{diag}_{x}u_\lambda(x),
\qquad
V_\lambda=H^{\otimes\rho}
  \operatorname{diag}_{x}v_\lambda(x)
  H^{\otimes\rho}.
\]
The complex phase functions $u_\lambda,v_\lambda$ on $x\in\mathbb{F}_2^\rho$ retain all Pauli-product signs and scalar factors.
Reducing the blocks' binary cross-commutation matrix constructs this basis and identifies $\rho$ anticommuting generator pairs.

For $w_\lambda\in\{u_\lambda,v_\lambda\}$, its standard Walsh--Hadamard transform is
\[
\widehat{w}_\lambda(a)
=
2^{-\rho}
\sum_{x\in\mathbb{F}_2^\rho}
(-1)^{a\cdot x}w_\lambda(x).
\]
Since $V_\lambda|x\rangle=\sum_b\widehat v_\lambda(b)|x\oplus b\rangle$, each nonzero coefficient of $\widehat v_\lambda$ identifies a bit-flip pattern that $V_\lambda$ can induce.
A flip $b$ changes the sign of the Walsh components indexed by $a\cdot b=1$.
For commutation, all of these components must have zero coefficients in $u_\lambda$.

\begin{theorem}[Swap rule]
\label{thm:swap}
Two CFPPs $U$ and $V$ commute if and only if, for every assignment $\lambda$ of the preserved eigenvalues,
\begin{equation}
\label{eq:rule}
\widehat u_\lambda(a)\neq0,\quad \widehat v_\lambda(b)\neq0
\quad\Longrightarrow\quad
a\cdot b=0
\end{equation}
for all $a,b\in\mathbb{F}_2^\rho$.
Equivalently, the binary spans of the nonzero indices of $\widehat u_\lambda$ and $\widehat v_\lambda$ are orthogonal over $\mathbb{F}_2$ for every $\lambda$.
\end{theorem}

\begin{proof}
For fixed eigenvalues $\lambda$, the coefficient of $|x\oplus b\rangle$ in $(U_\lambda V_\lambda-V_\lambda U_\lambda)|x\rangle$ is
\[
\widehat v_\lambda(b)\bigl(u_\lambda(x\oplus b)-u_\lambda(x)\bigr).
\]
It vanishes for all $x,b$ exactly when $u_\lambda(x\oplus b)=u_\lambda(x)$ whenever $\widehat v_\lambda(b)\neq0$.
Shifting $x$ by $b$ multiplies the Walsh coefficient $\widehat u_\lambda(a)$ by $(-1)^{a\cdot b}$, so uniqueness of the Walsh expansion makes this condition equivalent to \cref{eq:rule}.
Both blocks preserve these eigenspaces, which span the full state space, giving the result.
\end{proof}

For the example above, $\rho=2$, and the tables list each block's phases and Walsh coefficients.
\par\smallskip
\noindent
\begin{minipage}[t]{0.49\linewidth}
\centering\scriptsize
$q_2=0$, $\lambda=+1$\par\smallskip
\setlength{\tabcolsep}{1.8pt}
\begin{tabular}{@{}ccc@{\hspace{6pt}}ccc@{}}
\toprule
$a$ & $u_\lambda(a)$ & $\widehat u_\lambda(a)$ & $b$ & $v_\lambda(b)$ & $\widehat v_\lambda(b)$ \\
\cmidrule(r){1-3}\cmidrule(l){4-6}
$00$ & $-i$ & $1/2$ & $00$ & $1$ & $1$ \\
$01$ & $1$ & $-i/2$ & $01$ & $1$ & $0$ \\
$10$ & $1$ & $-i/2$ & $10$ & $1$ & $0$ \\
$11$ & $i$ & $-1/2$ & $11$ & $1$ & $0$ \\
\bottomrule
\end{tabular}
\end{minipage}\hfill
\begin{minipage}[t]{0.49\linewidth}
\centering\scriptsize
$q_2=1$, $\lambda=-1$\par\smallskip
\setlength{\tabcolsep}{1.8pt}
\begin{tabular}{@{}ccc@{\hspace{6pt}}ccc@{}}
\toprule
$a$ & $u_\lambda(a)$ & $\widehat u_\lambda(a)$ & $b$ & $v_\lambda(b)$ & $\widehat v_\lambda(b)$ \\
\cmidrule(r){1-3}\cmidrule(l){4-6}
$00$ & $1$ & $1$ & $00$ & $-i$ & $1/2$ \\
$01$ & $1$ & $0$ & $01$ & $1$ & $-1/2$ \\
$10$ & $1$ & $0$ & $10$ & $i$ & $-i/2$ \\
$11$ & $1$ & $0$ & $11$ & $1$ & $-i/2$ \\
\bottomrule
\end{tabular}
\end{minipage}
\par\smallskip

For example, when $\lambda=+1$, $\widehat u_{+1}(a)\neq0$ for all $a\in\{00,01,10,11\}$, whereas $\widehat v_{+1}(b)\neq0$ only for $b=00$.
Thus $a\cdot b=0$ for every pair of nonzero Walsh coefficients.
This means that $V_\lambda$ connects only basis states assigned the same phase by $U_\lambda$, so the blocks can be applied in either order.

Note that these previous criteria certify block commutation only for $\rho\leq1$.
Indeed, ordinary pairwise commutation has $\rho=0$, while the four-rotation MCR~\cite{mori2025mcr} is a $\rho=1$ case with complementary eigenvalue conditions.
Therefore, neither criterion recognizes the swap in the example above.
The PCDC criterion applies to arbitrary $\rho$ and gives a necessary and sufficient condition for block commutation.

PCDCs also capture commutation caused by phase periodicity.
For $k\ge3$, consider the following two blocks on $2k$ qubits:
\begin{align*}
U_k&=\left[\sum_{a\in\Fb^k}\Pt{Z}_1
\prod_{j=1}^{k}\Pt{Z}_{j+1}^{a_j}
\prod_{j=1}^{k-1}\Pt{Z}_{k+j+1}^{a_ja_{j+1}}\right],\\
V_k&=[\Pt{X}_1(\Pt{I}+\Pt{Z}_{k+2})(\Pt{I}+\Pt{Z}_{k+3})].
\end{align*}
All cross pairs of axes anticommute, giving $\rho=1$.
Nevertheless, $U_kV_k=V_kU_k$, and no four-rotation MCR applies to these blocks.
We leave the proof to interested readers.
These commuting blocks yield the general $\Id{1}$ commutator construction in \cref{sec:teko-def}.

\subsection{Hypergraph-guided search}
\label{sec:alg}

\suppressfloats[t]
\begin{figure}[t]
\centering
\begin{tikzpicture}[x=1mm,y=1mm,font=\scriptsize,
  bk/.style={draw,fill=white,minimum width=2.6mm,minimum height=4.7mm,inner sep=0pt,font=\fontsize{5}{6}\selectfont},
  gr/.style={bk,fill=black!22},
  he/.style={draw,fill=black!70,minimum size=1.7mm,inner sep=0pt},
  run/.style={densely dashed,black!60,rounded corners=0.6mm},
  swap/.style={{Stealth[length=2.5pt,width=3.5pt]}-{Stealth[length=2.5pt,width=3.5pt]},line width=0.8pt,black!45},
  taken/.style={swap,black,line width=1.0pt},
  flow/.style={-{Stealth[length=3pt,width=4.5pt]},line width=0.9pt,black!55},
  cue/.style={font=\scriptsize,inner sep=0pt}]

\begin{scope}[yshift=4mm]
\draw[black!55] (-0.5,1.4)--(27.5,1.4) (-0.5,-1.4)--(27.5,-1.4);
\foreach \i in {1,...,8} {\node[bk] (a\i) at (\i*3.3-1.8,0) {\i};}
\node[he] (e1) at (4.8,-14.5) {};
\node[he] (e2) at (14.7,-14.5) {};
\node[he] (e3) at (24.6,-14.5) {};
\foreach \m in {1,6} {\draw[black!60] (e1)--(a\m.south);}
\foreach \m in {2,5,7} {\draw[line width=0.9pt] (e2)--(a\m.south);}
\foreach \m in {3,4,8} {\draw[black!60] (e3)--(a\m.south);}
\foreach \e/\g in {e1/2,e2/1,e3/1} {\node[cue,anchor=north] at ([yshift=-0.6mm]\e.south) {$g{=}\g$};}
\end{scope}
\node[cue] at (13,-19) {(a) Hypergraph construction};

\begin{scope}[xshift=34mm]
\foreach \y in {0,-11} {\draw[black!55] (-0.5,\y+1.4)--(36.6,\y+1.4) (-0.5,\y-1.4)--(36.6,\y-1.4);}

\foreach \i/\x/\s in {1/1.5/bk,2/4.8/gr,3/8.1/bk,4/13.9/bk,5/19.7/gr,6/25.5/bk,7/31.3/gr,8/34.6/bk} {\node[\s] (p\i) at (\x,0) {\i};}
\foreach \a/\b in {1/3,4/4,5/5,6/6,7/8} {\draw[run] ([xshift=-0.45mm,yshift=-0.5mm]p\a.south west) rectangle ([xshift=0.45mm,yshift=0.5mm]p\b.north east);}
\node[cue] at (4.8,-4.3) {$U$};
\node[cue] at (13.9,-4.3) {$V$};
\draw[taken] (4.8,5.2) to[bend left=35] node[cue,above=0.6mm] {$\Delta\Phi$} (13.9,5.2);
\draw[swap] (25.5,5.2) to[bend left=35] node[cue,above=0.6mm] {$\Delta\Phi$} (32.95,5.2);

\draw[flow] (18.1,-4.2)--(18.1,-6.4);

\foreach \i/\x/\s in {4/1.5/bk,1/7.3/bk,2/10.6/gr,3/13.9/bk,5/19.7/gr,6/25.5/bk,7/31.3/gr,8/34.6/bk} {\node[\s] (q\i) at (\x,-11) {\i};}
\foreach \a/\b in {4/4,1/3,5/5,6/6,7/8} {\draw[run] ([xshift=-0.45mm,yshift=-0.5mm]q\a.south west) rectangle ([xshift=0.45mm,yshift=0.5mm]q\b.north east);}
\node[cue] at (1.5,-15.3) {$V$};
\node[cue] at (10.6,-15.3) {$U$};
\draw[swap] (25.5,-5.8) to[bend left=35] (32.95,-5.8);
\end{scope}
\node[cue] at (52.05,-19) {(b) Potential-driven reordering};
\end{tikzpicture}
\caption{Two-step GTO workflow.}
\label{fig:search}
\vspace{-3mm}
\end{figure}
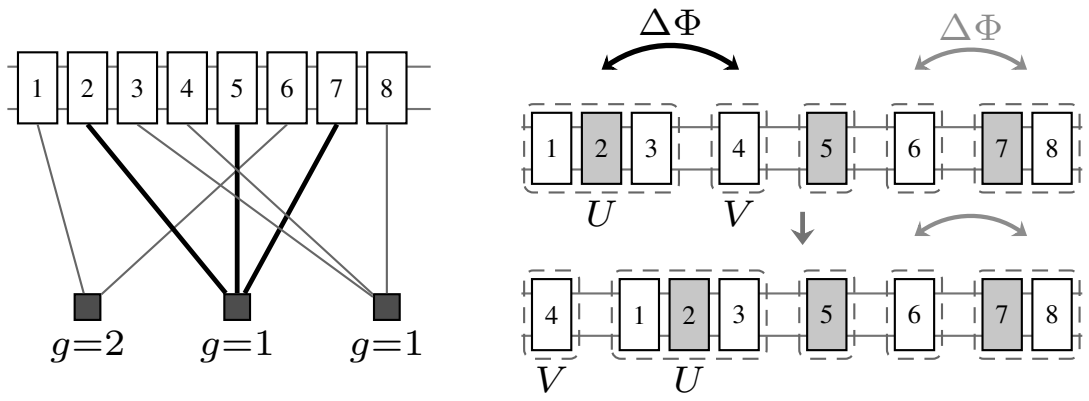

PCDCs determine which blocks can be swapped, but not which swaps are worthwhile.
GTO identifies profitable groups of rotations with a gain hypergraph, then reorders blocks to bring them together for resynthesis (\cref{fig:search}).

\noindent\textbf{Hypergraph construction.}
To guide the bidirectional swaps, we construct a hypergraph whose vertices are the \texttt{T} rotations in time order.
Each hyperedge $e$ is a set of pairwise commuting rotations with positive resynthesis gain
\[
g(e)=|e|-t(e).
\]
Here $t(S)$ is the number of \texttt{T} gates left after resynthesizing a commuting set $S$ with TOHPE and FastTODD refinement~\cite{vandaele2025fasttodd}.
The simplest edge joins two separated rotations about the same axis, which can be merged and cancelled when brought together.
Larger edges capture groups that can save \texttt{T} gates through joint resynthesis.

\noindent\textbf{Potential-driven block reordering.}
GTO considers swapping two adjacent blocks $U$ and $V$ to expose resynthesis gains or remove blockers between an edge's members.
We score a swap by the change $\Delta\Phi$ in the potential of the full ordering
\[
\Phi=\sum_{B}\bigl(|B|-t(B)\bigr)+\alpha\sum_{x}\max_{e\ni x}\frac{g(e)}{|e|\,(1+b(e))},
\]
where $B$ ranges over maximal consecutive blocks of pairwise commuting rotations, $x$ over rotations, and $b(e)$ counts rotations inside $e$'s span that anticommute with a member.

Intuitively, the first term measures the \texttt{T} gates removable from the current blocks.
The second rewards progress toward gathering edges, weighted by $\alpha>0$.
Each rotation contributes only its best incident edge, or zero if it has none, to limit double counting.
In \cref{fig:search}(b), the selected swap moves blocker $4$ outside the span of the grey edge members, reducing $b(e)$ from two to one.

Among swaps allowed by PCDCs, GTO takes one with the largest positive $\Delta\Phi$, breaking ties randomly.
If no single swap helps, it tries a sequence of legal swaps that gathers an edge's members and increases $\Phi$.
When neither improves the potential, GTO groups consecutive, pairwise commuting rotations into CFPPs and applies LTO.

\begin{figure}[b]
\centering
\includegraphics[width=\columnwidth]{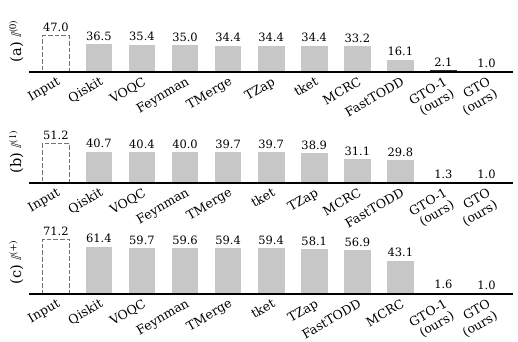}
\caption{Geometric mean optimality gaps by TEKO class, with methods sorted by decreasing gap.
GTO-1 uses one iteration and GTO runs to convergence.}
\label{fig:teko}
\end{figure}

In our implementation, we set $\alpha=0.25$.
To control the computational cost of hypergraph construction and swap enumeration, we constrain the algorithm in two ways:
\begin{enumerate}
    \item Sequences of more than 640 rotations are split into windows of 320 rotations that are reordered independently, with the window boundaries shifted by half a window in each iteration.
    This bounds the number of hyperedges and candidate swaps to test.
    \item The PCDC test is applied only to pairs with $\rho\le 12$ and at most 4{,}096 eigenvalue assignments of the common center.
    Pairs exceeding either limit are treated as noncommuting.
    This limits the cost of a single test.
\end{enumerate}

Finally, since resynthesis changes the rotations and can expose new profitable groupings, GTO repeats hypergraph construction, block reordering, and LTO iteratively.
Later iterations randomly reorder rotations through ordinary commutation, and only outputs that do not increase \texttt{T}-count are retained.
GTO stops after three consecutive iterations without a reduction in \texttt{T}-count.

\setlength{\textfloatsep}{10pt plus 2pt minus 2pt}

\section{Evaluation}
\label{sec:eval}

We showed in \cref{sec:study} that even leading optimizers leave substantial optimality gaps on TEKO.
We now evaluate whether PCDC-guided reordering and resynthesis can close these gaps and reduce resource costs on practical circuits.

\noindent\textbf{Setup.}
We implement both PCDC and GTO using Python.\footnote{The GTO implementation and TEKO generator are available at \url{https://github.com/Nozidoali/GTO}.}
GTO-1 runs one complete iteration, while GTO-$\infty$, abbreviated GTO, stops after three consecutive iterations without a decrease in \texttt{T}-count.
We validate the PCDC criterion, circuit transformations, and optimized outputs against independent full state-vector simulation.
Experiments run on AMD EPYC 7V13 CPUs and $1$\,TiB RAM.

Throughout the evaluation, we use the following methods: TMerge and the complete MCRC compiler~\cite{mori2025mcr}, FastTODD~\cite{vandaele2025fasttodd}, VOQC~\cite{hietala2021voqc}, Feynman~\cite{amy2014tpar}, TZap~\cite{albarghouthi2026tzap}, tket~\cite{sivarajah2021tket}, and Qiskit~\cite{qiskit2024}.
TMerge uses MCRC's merging stage alone, while MCRC runs its full optimization with at most $n$ iterations.
FastTODD runs FastTMerge, internal-Hadamard optimization, and ancilla-free FastTODD resynthesis.
VOQC uses its default \texttt{optimize} pipeline, Feynman uses \texttt{-O2}, and TZap 0.8.0 uses \texttt{O3}.
For pytket 2.18.5, we report the lower \texttt{T}-count from \texttt{PauliSimp} and \texttt{GreedyPauliSimp}.
Qiskit 2.6.1 uses its level-3 Clifford+\texttt{T} preset.

\subsection{Comparison on TEKO}
\label{sec:teko}

GTO completely closes the optimality gap on all \numTekoSmallInputs{} TEKO inputs, reaching $\gamma=1$ in every class (\cref{fig:teko}).
Most other tested pipelines use neither TODD-style resynthesis nor MCR-style block swaps, leaving gaps close to those of TMerge.
FastTODD and MCRC exploit these respective mechanisms and achieve additional reductions, but remain far from the certified optima.
GTO-1 already outperforms both baselines in geometric mean gap in every class, with further iterations needed to close the remaining gaps.

\begin{figure}[t]
\centering
\includegraphics[width=\columnwidth]{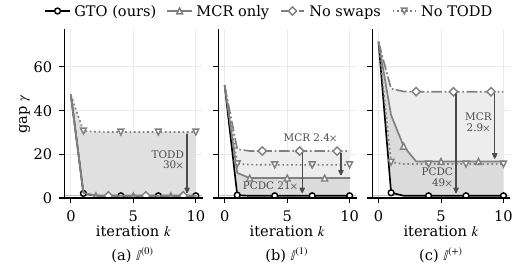}
\caption{GTO ablation on TEKO. $y$-axis is geometric mean gap $\gamma$ after each iteration $k$.}
\label{fig:ablation}
\end{figure}

\noindent\textbf{Ablation.}
As shown in \cref{sec:hard}, FastTODD and MCRC have complementary failure modes.
To test whether GTO's gains go beyond combining FastTODD resynthesis with MCR swaps, we compare three ablations, each changing one component while keeping the other search settings fixed:
\begin{itemize}[leftmargin=*, nosep, topsep=2pt]
\item \textbf{No swaps} retains resynthesis but restricts the swap test to ordinary commutation.
Comparing it with GTO isolates the contribution of block swaps.
\item \textbf{MCR only} replaces the PCDC test with ordinary commutation and four-rotation MCR patterns, retaining the TODD resynthesis.
\item \textbf{No TODD} retains PCDC swaps but uses only same-axis merging for both gain estimates and final resynthesis.
\end{itemize}

The results confirm that TODD-style resynthesis suffices to eliminate the within-CFPP redundancy in $\Id{0}$ (\cref{fig:ablation}(a)).
All variants retaining it reach the certified optima after repeated iterations, whereas No TODD leaves a geometric mean gap of $30.2\times$.

Across CFPPs, the key comparison is between MCR only and GTO, which use the same local resynthesis procedure and search settings but different commutation tests (\cref{fig:ablation}(b,c)).
MCR only leaves gaps of $9.1\times$ on $\Id{1}$ and $16.7\times$ on $\Id{+}$, while PCDC-guided GTO closes both.
These gaps isolate the contribution of PCDCs beyond combining MCR swaps with TODD.
The larger gap on $\Id{+}$ highlights the growing importance of broader commutation coverage as optimization spans more CFPPs.

\subsection{Comparison on Clifford+\texttt{T} benchmarks}
\label{sec:apps}

Although GTO closes the optimality gaps on TEKO, these randomized benchmarks implement simple seed unitaries.
To assess GTO's practical usefulness, we evaluate whether it reduces \texttt{T}-count and lattice-surgery volume on arithmetic and reversible circuits.
We select FastTODD and MCRC as baselines because they were the two strongest existing methods in our TEKO evaluation (\cref{fig:teko}).

\begin{table}[t]
\centering
\caption{\texttt{T}-count and total space-time volume (tile-steps) on standard Clifford+\texttt{T} circuits.}
\label{tab:cliffordt}
\scriptsize
\setlength{\tabcolsep}{1.2pt}
\begin{tabular*}{\columnwidth}{@{\extracolsep{\fill}}lrrrr|rrr@{}}
\toprule
Circuit & $n$ & Input & FastTODD & MCRC & GTO-1 & GTO$_{\textsc{mcr}}$ & GTO-$\infty$ \\
\midrule
\texttt{adder\_8} & 24 & 399 & 171 & 173 & 154 & 162 & \textbf{153} \\
\texttt{barenco\_tof\_3} & 5 & 28 & \textbf{16} & \textbf{16} & \textbf{16} & \textbf{16} & \textbf{16} \\
\texttt{barenco\_tof\_4} & 7 & 56 & 28 & 28 & \textbf{24} & 28 & \textbf{24} \\
\texttt{barenco\_tof\_5} & 9 & 84 & 40 & 40 & \textbf{32} & 40 & \textbf{32} \\
\texttt{barenco\_tof\_10} & 19 & 224 & 100 & 100 & \textbf{72} & 100 & \textbf{72} \\
\texttt{csla\_mux\_3} & 15 & 70 & 58 & 62 & \textbf{40} & \textbf{40} & \textbf{40} \\
\texttt{csum\_mux\_9} & 30 & 196 & 77 & 84 & 73 & \textbf{71} & \textbf{71} \\
\texttt{grover\_5} & 9 & 336 & 166 & 166 & \textbf{154} & 166 & \textbf{154} \\
\texttt{ham15-high} & 20 & 2{,}457 & 1{,}018 & 1{,}013 & 968 & 998 & \textbf{936} \\
\texttt{ham15-low} & 17 & 161 & 97 & \textbf{89} & 93 & 94 & 93 \\
\texttt{ham15-med} & 17 & 574 & 212 & 208 & 216 & 197 & \textbf{193} \\
\texttt{hwb6} & 7 & 105 & 75 & 73 & 69 & \textbf{66} & \textbf{66} \\
\texttt{hwb8} & 12 & 5{,}887 & 3{,}512 & 3{,}495 & 3{,}356 & 3{,}209 & \textbf{3{,}200} \\
\texttt{mod\_mult\_55} & 9 & 49 & 34 & 35 & \textbf{20} & \textbf{20} & \textbf{20} \\
\texttt{mod\_red\_21} & 11 & 119 & 73 & 73 & 68 & 67 & \textbf{64} \\
\texttt{mod\_adder\_1024} & 28 & 1{,}995 & 1{,}011 & 1{,}011 & 972 & \textbf{933} & \textbf{933} \\
\texttt{qcla\_com\_7} & 24 & 203 & 95 & 95 & \textbf{91} & \textbf{91} & \textbf{91} \\
\texttt{qcla\_adder\_10} & 36 & 238 & 161 & 162 & \textbf{131} & 139 & \textbf{131} \\
\texttt{qcla\_mod\_7} & 26 & 413 & 237 & 237 & 223 & \textbf{204} & \textbf{204} \\
\texttt{qft\_4} & 5 & 69 & 67 & 65 & 67 & \textbf{64} & \textbf{64} \\
\texttt{rc\_adder\_6} & 14 & 77 & \textbf{47} & \textbf{47} & \textbf{47} & \textbf{47} & \textbf{47} \\
\texttt{tof\_3} & 5 & 21 & \textbf{15} & \textbf{15} & \textbf{15} & \textbf{15} & \textbf{15} \\
\texttt{tof\_4} & 7 & 35 & \textbf{23} & \textbf{23} & \textbf{23} & \textbf{23} & \textbf{23} \\
\texttt{tof\_5} & 9 & 49 & \textbf{31} & \textbf{31} & \textbf{31} & \textbf{31} & \textbf{31} \\
\texttt{tof\_10} & 19 & 119 & \textbf{71} & \textbf{71} & \textbf{71} & \textbf{71} & \textbf{71} \\
\texttt{vbe\_adder\_3} & 10 & 70 & 24 & 24 & \textbf{23} & \textbf{23} & \textbf{23} \\
\midrule
Total \texttt{T} &  & 14{,}034 & 7{,}459 & 7{,}436 & 7{,}049 & 6{,}915 & \textbf{6{,}767} \\
\multicolumn{2}{@{}l}{Total space-time volume} & 8.54M & -- & 5.31M & \textbf{4.78M} & 5.24M & 5.21M \\
\bottomrule
\end{tabular*}

\end{table}

\subsubsection{\texttt{T}-count}
We compare FastTODD, MCRC, GTO-1, and GTO-$\infty$ on \numCtTableCircuits{} arithmetic and reversible circuits from Amy et al.~\cite{amy2014tpar}, with each Toffoli gate implemented using seven \texttt{T} gates (\cref{tab:cliffordt}).
From the original benchmark suite, we omit the eight circuits that consist of a single CFPP, including the GF multipliers and \texttt{mod5\_4}, because they have no blocks to swap and their optimization therefore reduces to LTO.
GTO$_{\textsc{mcr}}$ denotes the MCR-only ablation of GTO-$\infty$, which replaces the PCDC swap test with the MCR test.

Compared with TEKO, many of these arithmetic circuits contain only a few CFPPs, leaving fewer block-reordering opportunities and making further \texttt{T}-count reduction harder.
Nevertheless, GTO improves on the best results of the evaluated baselines on several circuits (\cref{tab:cliffordt}).
These gains demonstrate the benefit of expanding the search space and confirm PCDC-guided block swaps expose new groupings of rotations for joint resynthesis.

\subsubsection{Technology-dependent cost}

\begin{figure}[t]
\centering
\includegraphics[width=\columnwidth]{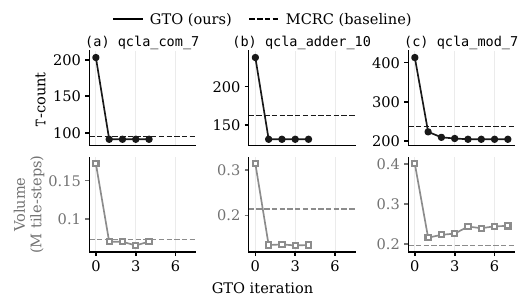}
\caption{GTO iteration traces of \texttt{T}-count (top) and lattice-surgery volume (bottom).}
\label{fig:volume}
\end{figure}

Although \texttt{T}-count is a useful proxy for fault-tolerant resource costs, we also evaluate whether its reduction translates into lower implementation costs.
We therefore consider surface-code lattice surgery, an approach suited to superconducting-qubit architectures~\cite{horsman2012lattice,litinski2019game}.
We compile inputs and outputs with MiniFlash~\cite{wang2026miniflash} using one shared magic-state factory and measure space-time volume in tile-steps.
The recorded FastTODD outputs omit the complete Clifford component needed for this compilation, so we have to exclude FastTODD from the volume comparison.
Across all \numCtTableCircuits{} circuits, GTO-$\infty$ reduces total volume by \numCtVRedGto{}\% against the input and by \numCtVGtoVsMcrc{}\% against MCRC (\cref{tab:cliffordt}).
GTO-1 has the lowest total volume, \numCtTableVRedOne{}\% below the input.

A lower \texttt{T}-count does not always give a lower volume.
GTO-$\infty$ uses fewer \texttt{T} gates than GTO-1 but has a higher total volume (\cref{tab:cliffordt}).
\Cref{fig:volume} follows both costs through the iterations on three QCLA circuits.
Both costs fall on \texttt{qcla\_adder\_10}, whereas later iterations of \texttt{qcla\_mod\_7} reduce \texttt{T}-count but increase volume.
On \texttt{qcla\_com\_7}, volume changes even when \texttt{T}-count stays fixed.
The search minimizes \texttt{T}-count, while volume also depends on the \texttt{CNOT} ladders and their layout.
This motivates future work on incorporating lattice-surgery volume estimates into the search objective.

\subsection{Hamiltonian simulation with arbitrary angles}
\label{sec:rz}

Since the PCDC criterion holds for arbitrary rotation angles (\cref{thm:swap}), we can extend GTO beyond \texttt{T}-count reduction to general Clifford+\texttt{Rz} circuit optimization.
In this setting, we replace phase-polynomial resynthesis with same-axis angle merging and minimize the number of non-Clifford rotations.

\begin{figure}[t]
\centering
\includegraphics[width=0.96\linewidth,trim=0bp 9bp 0bp 3bp,clip]{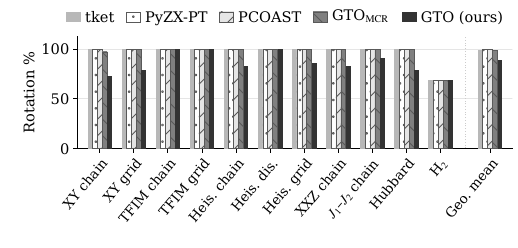}
\caption{Remaining non-Clifford rotations as a percentage of the input.
Model bars use summed counts, and the geometric mean uses per-circuit ratios.}
\label{fig:rz}
\end{figure}

We evaluate first-order Trotter circuits~\cite{lloyd1996universal,childs2021trotter} for XY, transverse-field Ising (TFIM), Heisenberg, XXZ, and $J_1$-$J_2$ spin models, the Fermi--Hubbard chain, and H$_2$.
GTO keeps rotation angles symbolic, preserving the parameter relations imposed by each Hamiltonian.
The baselines use matching numeric parameter assignments.
\Cref{fig:rz} compares the remaining non-Clifford rotations after tket~\cite{sivarajah2021tket}, PyZX phase teleportation (PyZX-PT)~\cite{kissinger2020tcount}, PCOAST~\cite{paykin2023pcoast}.

GTO reduces the rotation count on the XY, uniform-field Heisenberg, XXZ, $J_1$-$J_2$, and Hubbard circuits, where the three baseline pipelines leave the inputs unchanged.
These reductions arise from block swaps that expose same-axis rotations for angle merging.
With the same search restricted to MCR swaps, GTO$_{\textsc{mcr}}$ reduces only the XY chain, by 2.9\%, so these reductions rely on PCDC-certified swaps.
Disordered-field Heisenberg and TFIM show no further reduction, while all methods perform the same merges on H$_2$.
These results demonstrate that PCDC-guided reordering can reduce non-Clifford rotation counts in practical circuits beyond the Clifford+\texttt{T} setting.

\subsection{Compilation overhead}
\label{sec:scal}

\begingroup
\setlength{\intextsep}{3pt}
\begin{wrapfigure}{r}{36mm}
\centering
\setlength{\abovecaptionskip}{2pt}
\includegraphics[width=\linewidth]{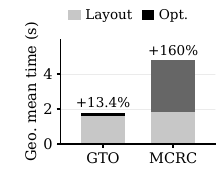}
\caption{Compilation time.}
\label{fig:runtime}
\end{wrapfigure}

Even when circuit synthesis is treated as a one-time cost, algorithm design requires rapid, accurate feedback on the resource costs of candidate circuits.
Synthesis scalability also determines the circuit sizes that can be optimized in practice.
The practical benefit of these resource savings therefore also depends on the classical compilation time required to obtain them.
As shown in \cref{fig:runtime}, a single search with the Python implementation of GTO adds less compilation overhead than MCRC on the measured circuits.
Both timings exclude verification.
These results support integrating GTO before layout synthesis to obtain resource savings with modest additional compilation time.
\par\endgroup

\section{Conclusion}
\label{sec:conclusion}

PCDCs characterize exactly when two CFPPs commute, exposing optimization opportunities beyond ordinary commutation and MCR.
GTO combines this freedom to reorder blocks with phase-polynomial resynthesis, expanding which rotations can be optimized together.
TEKO reveals substantial optimality gaps in existing methods, while GTO closes these gaps on all evaluated instances.
These results establish broader block reordering as an important complement to strong local resynthesis.

Reductions in \texttt{T}-count, non-Clifford rotation count, and lattice-surgery volume on arithmetic and Hamiltonian-simulation circuits demonstrate the practical relevance of this approach.
Future work can better exploit PCDCs through improved hyperedge selection and potentials that guide longer sequences of swaps.
Incorporating technology-dependent costs into these decisions is also important: our volume results show that further \texttt{T}-count reductions can increase lattice-surgery cost.

More fundamentally, this paper points out that even optimal synthesis of every individual phase polynomial can leave substantial room for global \texttt{T}-count reduction.
The broader opportunity is therefore to optimize alternative decompositions of the same unitary, beyond resynthesizing fixed phase polynomials.
Our complete block-commutation criterion and TEKO's certified reference costs provide a foundation for studying optimality in this larger search space.

\section*{Acknowledgments}
H. Wang and J. Cong were supported by the National Science Foundation under Award Nos.~2533041 and OMA-2016245, the industrial partners of the Center for Domain-Specific Computing (\url{https://cdsc.ucla.edu/partners/}), and a gift from Google LLC.

J. Cong has financial interest in Google and IBM.

\flushcolsend
\bibliographystyle{IEEEtran}
\bibliography{refs}

\end{document}